\documentclass[twocolumn,trackchanges]{aastex701}
\usepackage{amsmath}
\usepackage{graphicx}
\usepackage{indentfirst}
\usepackage{float}
\usepackage{graphicx}
\usepackage{subcaption}
\usepackage{caption}
\usepackage{multirow}
\usepackage{CJK}
\usepackage{threeparttable}
\usepackage{amsmath}  

\renewcommand{\thefootnote}{\fnsymbol{footnote}}

\begin{document}
\begin{CJK*}{UTF8}{gbsn} 

\title{A Model Comparison of Power-law Forms for the Differential Energy Distribution of the Hyperactive Repeating FRB 20240114A}

\correspondingauthor{Jun-Jie Wei, Di Xiao, Xue-Feng Wu}

\author[0009-0008-6247-0645]{Wen-Long Zhang (张文龙)*}
\affil{Purple Mountain Observatory, Chinese Academy of Sciences, Nanjing 210023, China}
\affil{School of Astronomy and Space Sciences, University of Science and Technology of China, Hefei 230026, China}
\email{wlzhang@pmo.ac.cn}
\thanks{These two authors contributed equally to this work.}

\author[0000-0001-9217-7070]{Sheng-Lun Xie (谢升伦)*}
\affiliation{Institute for Astronomy and Astrophysics, Jinggangshan University, Ji'an, Jiangxi 343009, China}
\affiliation{Key Laboratory of Energy Conversion Optoelectronic Functional Materials of Jiangxi Education Institutes, School of Mathematics and Physics, Jinggangshan University, Ji'an, Jiangxi 343009, China}
\email{xiesl@jgsu.edu.cn}

\author[0000-0003-0162-2488]{Jun-Jie Wei (魏俊杰)}
\affil{Purple Mountain Observatory, Chinese Academy of Sciences, Nanjing 210023, China}
\affil{School of Astronomy and Space Sciences, University of Science and Technology of China, Hefei 230026, China}
\email[show]{jjwei@pmo.ac.cn}

\author[0000-0002-4304-2759]{Di Xiao (肖笛)}
\affil{Purple Mountain Observatory, Chinese Academy of Sciences, Nanjing 210023, China}
\affil{School of Astronomy and Space Sciences, University of Science and Technology of China, Hefei 230026, China}
\affil{State Key Laboratory of Radio Astronomy and Technology, Purple Mountain Observatory, Chinese Academy of Sciences, 10 Yuanhua Road, Nanjing 210023, China}
\email[show]{dxiao@pmo.ac.cn}

\author[0000-0003-0672-5646]{Shuang-Xi Yi (仪双喜)}
\affil{School of Physics and Physical Engineering, Qufu Normal University, Qufu, Shandong 273165, China}
\email{yisx2015@qfnu.edu.cn}

\author[0000-0002-6299-1263]{Xue-Feng Wu (吴雪峰)}
\affil{Purple Mountain Observatory, Chinese Academy of Sciences, Nanjing 210023, China}
\affil{School of Astronomy and Space Sciences, University of Science and Technology of China, Hefei 230026, China}
\email[show]{xfwu@pmo.ac.cn}

\begin{abstract}
Fast Radio Bursts (FRBs) are intense, millisecond-duration radio transients whose physical origin remains unclear. We present a simple framework of power-law functions for the differential energy distribution of repeating FRBs. Starting from $E^{-\alpha}$, we allow three optional modifications: a threshold shift $E\to E+E_0$ in the power-law factor, a low-energy factor $\exp(-E_b/E)$, and a high-energy factor $\exp(-E/E_c)$. Their combinations give eight models. We apply them to a sample of $11{,}553$ bursts of the hyperactive repeater FRB 20240114A detected by FAST. Forms without a high-energy cutoff are disfavoured, whereas the three BIC-competitive cutoff models (TCPL, Lb-CPL and Lb-TCPL) describe the full sample well ($\chi^2_\nu=0.86$--$1.14$). The time-resolved fits show that the index steepens from the burst-rich to the later, less active phase of the campaign. The cutoff energy shows no monotonic trend. The aim of this work is therefore to provide a simple framework that describes the energy distribution of the FAST repeater sample and that can be applied to larger samples.
\end{abstract}


\section{INTRODUCTION} 
Fast Radio Bursts (FRBs) are luminous, transient radio pulses whose physical origins remain elusive. Despite lasting only a few milliseconds, these energetic events can release an amount of energy comparable to the total solar output over an entire week. Their emission has been detected over a wide range of radio frequencies, even though individual bursts often appear band-limited (e.g., LOFAR detections of FRB 20180916B at 110--188 MHz \citep{2021ApJ...911L...3P}; GBT detections of FRB 121102 at 4--8 GHz \citep{2018ApJ...863....2G}). Understanding the emission mechanisms responsible for such brief and intense radio flashes poses a major challenge for modern astrophysics. The trigger mechanisms and the underlying radiation processes of FRBs remain open questions. Since the discovery of the first FRB nearly two decades ago \citep{2007Sci...318..777L}, advances in observational techniques and theoretical models have provided new insights. Nevertheless, many aspects of FRBs are still poorly understood and continue to puzzle the scientific community \citep{2019A&ARv..27....4P,2020Natur.587...45Z,2021SCPMA..6449501X,2023RvMP...95c5005Z}.

In 2020, the detection of FRB 200428 from the Galactic magnetar SGR J1935+2154, which was spatially and temporally coincident with a bright X-ray burst \citep{2020Natur.587...54C,2020Natur.587...59B,2021NatAs...5..372R,2021NatAs...5..378L}, firmly established a direct link between magnetars and FRBs, providing decisive evidence that magnetars can generate such radio bursts \citep{2020ApJ...897L..40D,2020ApJ...898L..55G,2020ApJ...904L...5X, 2020MNRAS.499.2319K}. Subsequent observations have revealed additional temporal and spatial coincidences between X-ray bursts from SGR J1935+2154 and FRB-like radio pulses \citep{Xie2025ApJS,2026MNRAS.546ag312W,2026A&A...707A.289T,2026ApJ...998L..44X}, further strengthening the magnetar-FRB connection.

Magnetars are a class of neutron stars characterized by their ultra-strong magnetic fields. They were first identified through the discovery of soft gamma-ray repeaters, which exhibit episodic bursts in the soft gamma-ray band. These bursts, often referred to as magnetar X-ray bursts (MXBs) \citep{2025ApJ...993...24W}, are short, intense, and frequently recurring, with their energy thought to originate from magnetic reconnection processes. SGR J1935+2154 is one of the most representative sources in this category. Even before the detection of FRB 200428, astronomers recognized that the strong magnetic fields around magnetars could facilitate highly coherent acceleration of electron populations, potentially giving rise to extreme radio transients such as FRBs \citep{2016ApJ...826..226K,2016ApJ...829...27D}.

Self-organized criticality (SOC), which describes slowly driven dissipative systems that exhibit threshold-triggered avalanche-like events leading to scale-free, power-law-like statistics, was originally proposed by \citet{1987PhRvL..59..381B}, and analogous avalanche-like behaviour was noted earlier by \citet{1986JGR....9110412K}. SOC has been widely used as a statistical framework for understanding bursty and explosive phenomena across a range of astrophysical and geophysical systems \citep{2007HiA....14...41Z,2011soca.book.....A,2025arXiv250500748A}. Characteristic SOC signatures, such as power-law distributions in event energies, durations, and waiting times, have been observed in earthquakes \citep{1989JGR....9415635B}, solar flares \citep{1999PhRvL..83.4662B}, X-ray binaries \citep{2022RAA....22f5012Z}, gamma-ray bursts (GRBs) \citep{2013NatPh...9..465W,2016ApJS..224...20Y,2025A&A...693A.290Z,2026ApJ..1009L...2Z}, and soft gamma-ray repeaters \citep{1996Natur.382..518C,2020MNRAS.491.1498C,2023RAA....23k5013Z,2024ApJ...967..108X,2026ApJ..1011L..21X}. These systems do have different physical drivers, however, and the analogy between them is mainly phenomenological, based on their statistical distributions. Magnetar burst phenomena, and possibly some models of GRBs, can be understood in terms of magnetic energy release (e.g., via magnetic reconnection) \citep{2006Sci...311.1127D}. In particular, insights from solar flare studies have shown that magnetic reconnection processes can naturally produce SOC-like behavior. By analogy, if magnetar bursts are indeed predominantly powered by magnetic reconnection, then one might expect them to exhibit SOC-like characteristics in parameters such as energy, duration, and flux. Such SOC-like features, including power-law distributions in energy or duration, have been reported in the statistical distributions of MXBs during multiple active periods of SGR J1935+2154 and other SGRs \citep{2021ApJ...920..153W,2022MNRAS.510.1801S,2023RAA....23k5013Z,2024ApJS..274...14X}. In this work we consider the energy distribution only; the temporal features, such as the waiting-time distribution, have been discussed by \cite{2026arXiv260819713Z}.

Although the presence of a power-law distribution alone does not allow us to unambiguously identify a system as being in an SOC state, demonstrating that the FRB energy distribution follows such a form is an important step and provides a quantitative benchmark for theoretical models.
Compared with non-repeating (one-off) FRBs, the more active repeating FRBs, which exhibit multiple bursts, are particularly well suited for statistical studies. Using the earliest sparse observational sample of the first repeating source, FRB 20121102A, \cite{2017JCAP...03..023W} found possible power-law behavior in energy, duration, and other parameters. Subsequent studies with larger samples have confirmed this approximate power-law distribution \citep{2019ApJ...882..108W,2020MNRAS.491.1498C,2021ApJ...920L..23Z}. However, the standard differential distribution ($\frac{dN}{dx}$) exhibits large fluctuations and a significant deficit of events at the low-energy end. These features could be attributed to incomplete sampling and observational thresholds. For the cumulative distribution ($N(>x)$), which tends to smooth out bin-to-bin fluctuations, noticeable residuals relative to a pure power law still remain. Some scale-invariance features have also been demonstrated in this FRB, yet statistically robust evidence for genuine SOC characteristics remains elusive. For other repeating FRBs observed later with even larger sample sizes, this seemingly expected power-law distribution becomes increasingly difficult to pin down, although scale-invariance features have been identified in subsequent studies \citep{2021ApJ...920..153W,2022MNRAS.510.1801S,2024ApJ...968...40G}. 

\cite{2025ApJ...979L..42W} found a broken power-law distribution in the cumulative energy distributions of three active repeating FRBs (FRBs 20121102A, 20201124A and 20220912A). In their starquake model, the break occurs when the fracture depth reaches the crustal thickness. Although this represents a significant breakthrough in combining data analysis with theory, a pure power-law form is not obviously recovered in the differential distribution. This raises the question of whether detailed differential-distribution modeling, rather than cumulative distributions alone, can provide more insight.

The hyperactive repeater FRB~20240114A, discovered by CHIME \citep{2026ApJ...997..334S}, provides an ideal data set for such an investigation. It has been extensively monitored by multiple facilities across a wide range of radio frequencies, including MeerKAT \citep{2024MNRAS.533.3174T}, uGMRT \citep{2025ApJ...989...15P}, the GBT \citep{2025ApJS..278...49X}, Effelsberg \citep{2026A&A...709A..47L,2025A&A...695L..10E}, TMRT \citep{2025ApJ...992..185W}, and Parkes/Murriyang \citep{2026arXiv260216409U,2026arXiv260512098L}, along with campaigns such as HyperFlash/\'{E}CLAT \citep{2026arXiv260518513O}. Among these, FAST has contributed the largest single sample of bursts to date \citep{2025arXiv250714707Z,2026SCPMA..6949512Z,2026ApJS..284...77N,2026ApJ...998..276Z}. This large and well-characterized data set enables us to perform a robust differential-distribution model comparison, which has been difficult with smaller samples from other repeaters.

This paper is organized as follows. In Section~\ref{sec:methods}, we describe the data sources and analysis methods used in this work, summarizing eight functional forms: the standard power-law model and several variants derived from it by incorporating observational and physical constraints. Section~\ref{sec:results} presents the model comparison procedure and its results. Finally, Section~\ref{sec:conclusions} provides a summary of the entire paper.

\begin{table*}[htbp!]
    \centering
    \renewcommand{\arraystretch}{1.8}
    \tabcolsep=0.6cm
    \begin{threeparttable}
    \caption{Summary of Power-law Variants with Threshold, Low-energy Break, and High-energy Cutoff.}
    \label{tab:pl-breakcut-types}
    \begin{tabular}{lll}
        \hline
        Formula & Name & Abbreviation \\
        \hline
        $E^{-\alpha}$ & Power Law & PL \\
        $(E+E_0)^{-\alpha}$ & Thresholded Power Law & TPL \\
        $E^{-\alpha}\exp\!\left(-\frac{E}{E_c}\right)$ & Cutoff Power Law & CPL \\
        $(E+E_0)^{-\alpha}\exp\!\left(-\frac{E}{E_c}\right)$ & Thresholded Cutoff Power Law & TCPL \\
        $\exp\!\left(-\frac{E_b}{E}\right)E^{-\alpha}$ & Low-break Power Law & Lb-PL \\
        $\exp\!\left(-\frac{E_b}{E}\right)(E+E_0)^{-\alpha}$ & Low-break Thresholded Power Law & Lb-TPL \\
        $\exp\!\left(-\frac{E_b}{E}\right)E^{-\alpha}\exp\!\left(-\frac{E}{E_c}\right)$ & Low-break Cutoff Power Law & Lb-CPL \\
        $\exp\!\left(-\frac{E_b}{E}\right)(E+E_0)^{-\alpha}\exp\!\left(-\frac{E}{E_c}\right)$ & Low-break Thresholded Cutoff Power Law & Lb-TCPL \\
        \hline
    \end{tabular}
    \begin{tablenotes}
        \footnotesize
        \item \textbf{Note.} $E_0$ is the low-end threshold parameter (Pareto scale), $E_b$ is the low-end break parameter (exponential suppression), $E_c$ is the high-end cutoff parameter, and $\alpha$ is the power-law index. These functional forms are general and not specific to energy distributions. They can be applied to other quantities such as duration, fluence, or waiting times. In this work, when applied to energy distributions, each model has a free normalization. 
    \end{tablenotes}
    \end{threeparttable}
\end{table*}

\begin{figure*}[htbp!]
\centering
\includegraphics[width=0.8\textwidth]{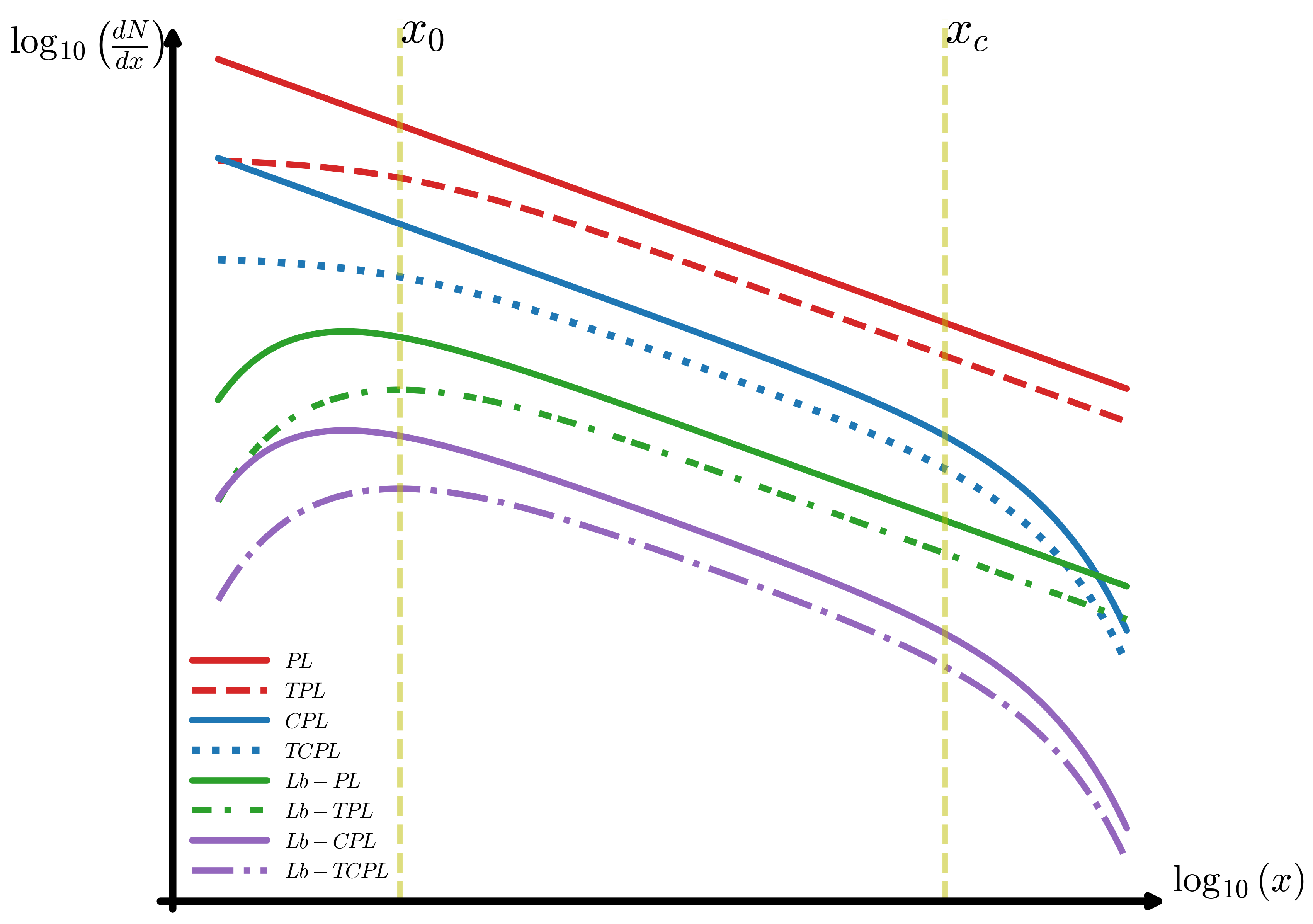}\\
\caption{Illustration of the eight power-law variants considered in this work, all derived from the generic form \(p(E)\propto f_{\mathrm{low}}(E)\,E^{-\alpha}\,g_{\mathrm{high}}(E)\). The low-energy terms allow a threshold shift $E_0$, an exponential suppression $\exp(-E_b/E)$, or both. The optional high-energy term is $\exp(-E/E_c)$. The abbreviations and explicit formulas are listed in Table~\ref{tab:pl-breakcut-types}.} 
\label{example}
\end{figure*}

\begin{figure}[htbp!]
\centering
\includegraphics[width=0.45\textwidth]{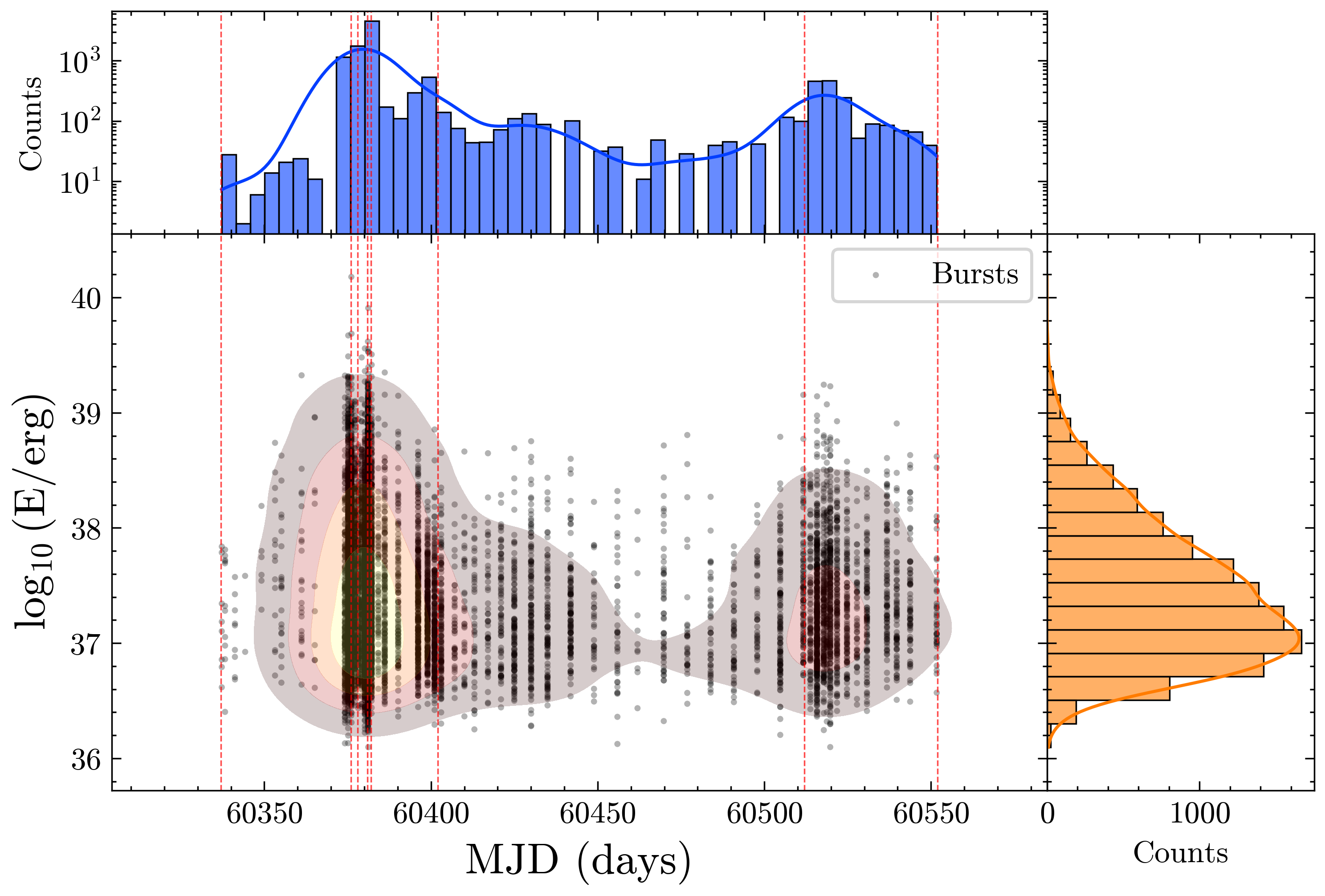}\\
\caption{Energy--MJD diagram for 11,553 observed bursts (gray points). The contour lines show the density levels of the joint distribution, as estimated via two-dimensional kernel density estimation (KDE). The dashed red vertical lines at MJD = 60337, 60376, 60378, 60381, 60382, 60402, 60512, 60552 define the boundaries of the seven time segments used for the evolution analysis: [60337, 60376), [60376, 60378), [60378, 60381), [60381, 60382), [60382, 60402), [60402, 60512), and [60512, 60552).}
\label{fig_energy_mjd}
\end{figure}

\section{Data and Methods}
\label{sec:methods}

\subsection{Functional Forms for Energy Distribution in SOC Systems}

We introduce a generalized model to describe the differential occurrence size distributions of nonlinear energy dissipation events. Specifically, we consider two families of models: (i) the Pareto-type distribution with low-energy suppression, which can be implemented either as a threshold $E_0$ \citep{2015ApJ...814...19A} or an exponential break $\exp\left(-\frac{E_b}{E}\right)$ to account for incomplete sampling, and (ii) a high-energy cutoff model, which incorporates an exponential cutoff at high energies parameterized by $E_c$ \citep{2021ApJ...909...69A}. All these models can be expressed in the following generic differential form:
\begin{equation}
p(E) = \frac{dN}{dE} \propto f_{\mathrm{low}}(E) \; E^{-\alpha} \; g_{\mathrm{high}}(E),
\label{eq:generic}
\end{equation}
where $f_{\mathrm{low}}(E)$ describes suppression at low energies (due to observational selection effects such as incompleteness) and $g_{\mathrm{high}}(E)$ accounts for a phenomenological high-energy cutoff (often used to represent a finite-size effect in SOC models). The specific forms, their names, abbreviations, and correspondence to the models are listed in Figure~\ref{example} and Table~\ref{tab:pl-breakcut-types}. Here and throughout, $E_0$ is the threshold parameter in the Pareto-type models, treated as a free parameter in the fitting procedure for thresholded models. The parameters $E_b$, $E_c$, and $\alpha$ are also treated as free parameters. For examples of the application of similar models to solar flares, stellar flares, and terrestrial data sets, we refer the reader to \citet{2021ApJ...909...69A} (their Table~1 and Figures~2-9).

\subsection{The Data of FRB 20240114A}
For this study, we use the burst sample from a monitoring campaign conducted with FAST between 28 January and 29 August 2024 \citep{2025arXiv250714707Z}. A total of 11,553 catalogued bursts were detected over 33.86 hours of observations. 

The isotropic-equivalent burst energy is calculated using the following equation \citep{2025arXiv250714707Z}:
\begin{equation}
E = (10^{39}\ \mathrm{erg})\ \frac{4\pi}{1+z}\left(\frac{D_{\mathrm{L}}}{10^{28}\ \mathrm{cm}}\right)^{2}\left(\frac{F_{\nu}}{\mathrm{Jy\cdot ms}}\right)\left(\frac{\Delta\nu}{\mathrm{GHz}}\right), 
\end{equation}
where $D_{\mathrm{L}}$ is the luminosity distance,  $F_{\nu}$ is the average fluence within the frequency range specific to each burst, and $\Delta \nu$ is the bandwidth of each burst. The derived energies depend on the assumed burst spectral shape and the adopted bandwidth for each burst. The host galaxy redshift is $z=0.1306$ \citep{2025ApJ...980L..24C}, corresponding to a luminosity distance $D_L=633.9$ Mpc. The diagram of energy versus modified Julian date (MJD) is shown in Figure~\ref{fig_energy_mjd}.

\subsection{Differential Distribution}
We construct the differential occurrence size distribution following the procedure detailed in \citet{2021ApJ...909...69A}, but with a modified binning scheme. For each burst sample, the observed energy range $[x_1, x_2]$ (where $x_1 = \min[E]$ and $x_2 = \max[E]$) is divided into logarithmic bins. The number of bins is set to \(n_{\rm bin} = \lfloor 5\log_{10}(x_2/x_1)\rfloor\), following the empirical prescription of \citet{2015ApJ...814...19A}, using an initial logarithmic grid that brackets both observed extrema. For the Gaussian fits, empty bins are merged before locating the peak. Only the bins at or above $E_{\rm start}$ enter the fits, so we distinguish the total number of histogram bins, $n_{\rm bin}$, from the number of fitted bins, $n_{\rm fit}$. For the full sample $n_{\rm bin}=20$, $n_{\rm fit}=17$ and $E_{\rm start}=0.65\times10^{37}$~erg (Table~\ref{fit_whole}). We do not apply a background subtraction. Instead, we define a lower bound $E_{\rm start}$ for the fitting range, which we identify with the geometric centre of the bin in which the binned differential count rate $N_{\rm diff}(E_j)=N_j/\Delta E_j$, defined below, reaches its maximum. Because the bin widths grow with energy, this is in general not the bin holding the largest number of events $N_j$. This data-derived $E_{\rm start}$ identifies the first bin centre included in the fit; it does not enter the model formulas (Equation~\ref{eq:generic} and Table~\ref{tab:pl-breakcut-types}).

For each bin $j$ with linear width $\Delta E_j$, the differential count is defined as $N_{\mathrm{diff}}(E_j) = N_j / \Delta E_j$, where $N_j$ is the number of events in that bin. The fits described below are performed on these binned differential distribution points \(\{E_j, N_{\mathrm{diff}}(E_j)\}\), not on the individual burst energies. The associated uncertainty is taken as the Poisson error
\begin{equation}
\sigma_{\mathrm{diff},j} = \frac{\sqrt{N_j}}{\Delta E_j}.
\end{equation}

\subsection{Model Selection}
\label{sec:model_selection}
In this work, we perform model fitting and parameter uncertainty estimation using the python module \texttt{emcee} \citep{2013PASP..125..306F}, which implements the Markov chain Monte Carlo (MCMC) method. 

The fits are carried out on the binned differential counts $\{E_j, N_{\rm diff}(E_j)\}$ with the Gaussian likelihood $\ln\mathcal{L} = -\frac{1}{2}\sum_j [N_{\rm diff}^{\rm theo}(E_j)-N_{\rm diff}^{\rm obs}(E_j)]^2/\sigma_{\rm diff,j}^2$. Appendix~\ref{app:poisson} repeats the comparison using a Poisson likelihood for the bin counts. Both likelihoods select Lb-CPL by BIC.

The goodness of fit is assessed using the standard reduced chi-square ($\chi^2_{\nu}$): 
\begin{equation}
\chi^2_{\mathrm{\nu}} = \frac{1}{n_{\mathrm{fit}} - n_{\mathrm{par}}} \sum_{j=1}^{n_{\mathrm{fit}}} \frac{\bigl[N_{\mathrm{diff}}^{\mathrm{theo}}(E_j) - N_{\mathrm{diff}}^{\mathrm{obs}}(E_j)\bigr]^2}{\sigma_{\mathrm{diff},j}^2},
\end{equation}
where $n_{\mathrm{fit}}$ is the number of bins (covering the fitting range \([E_{\rm start}, E_{\max}]\)) and $n_{\mathrm{par}}$ is the number of free parameters in the model. 

The best model for each data set is selected based on the Bayesian Information Criterion (BIC), with the Akaike Information Criterion (AIC) and its small-sample correction AICc used as cross-checks; the reduced chi-square $\chi^2_{\mathrm{\nu}}$ is used only as a diagnostic. The BIC is defined as:
\begin{equation}
\mathrm{BIC} = -2\ln L + k\ln N,
\end{equation}
and the AIC as
\begin{equation}
\mathrm{AIC} = -2\ln L + 2k,
\end{equation}
Here $L$ is the likelihood maximized over the allowed parameter ranges, $k$ includes the normalization, and $N=n_{\rm fit}$. We also compute $\mathrm{AICc}=\mathrm{AIC}+2k(k+1)/(N-k-1)$. We report marginal posterior medians with $1\sigma$ uncertainties for the parameters and evaluate $\chi^2_\nu$ at those medians. Separately, we maximize the likelihood numerically for each model, including limiting parameter values, to compute the information criteria in Tables~\ref{fit_whole}, \ref{fit_slides} and \ref{tab:poisson} and in the binning scan. The uniform prior ranges are $B\in[-3,8]$, $\alpha\in[0.6,3.0]$, $E_0\in[0,5]\times10^{37}$~erg, $E_b\in[0.001,100]\times10^{37}$~erg, and $E_c\in[1,1000]\times10^{37}$~erg. Here the model normalization is $10^B$ when energy is expressed in units of $10^{37}$ erg. We classify models within 5 of the minimum BIC or within 2 of the minimum AIC as competitive under the respective criterion \citep{BurnhamAnderson2004}.

\begin{table*}
    \centering
    \renewcommand{\arraystretch}{1.5}
    \tabcolsep=0.32cm
    \caption{Comparison of Fitting Results for Eight Models for FRB 20240114A.}
    \begin{tabular}{ccccccccc}
    \hline
    Model & $\alpha$ & $E_0$ & $E_b$ & $E_c$ & $\chi^2_\nu$ & BIC & AIC & AICc \\
          &          & ($10^{37}\,\mathrm{erg}$) & ($10^{37}\,\mathrm{erg}$) & ($10^{37}\,\mathrm{erg}$) &              &     &     &     \\
    \hline
    \hline
    PL & 1.703$^{+0.005}_{-0.005}$ & -- & -- & -- & 179.63 & 2700.11 & 2698.44 & 2699.30 \\
    TPL & 2.199$^{+0.020}_{-0.019}$ & 2.10$^{+0.09}_{-0.08}$ & -- & -- & 19.86 & 286.49 & 283.99 & 285.84 \\
    CPL & 1.182$^{+0.013}_{-0.013}$ & -- & -- & 45.96$^{+3.05}_{-2.78}$ & 11.32 & 167.05 & 164.55 & 166.39 \\
    TCPL & 1.587$^{+0.036}_{-0.036}$ & 0.73$^{+0.08}_{-0.08}$ & -- & 114.06$^{+13.66}_{-11.69}$ & 1.14 & 26.17 & 22.83 & 26.17 \\
    Lb-PL & 2.006$^{+0.010}_{-0.010}$ & -- & 1.447$^{+0.036}_{-0.035}$ & -- & 40.13 & 570.26 & 567.76 & 569.61 \\
    Lb-TPL & 2.198$^{+0.019}_{-0.019}$ & 2.08$^{+0.08}_{-0.08}$ & 0.005$^{+0.007}_{-0.003}$ & -- & 21.51 & 289.62 & 286.29 & 289.62 \\
    Lb-CPL & 1.514$^{+0.025}_{-0.026}$ & -- & 0.628$^{+0.049}_{-0.050}$ & 101.07$^{+9.92}_{-8.69}$ & 0.86 & 22.50 & 19.17 & 22.50 \\
    Lb-TCPL & 1.535$^{+0.034}_{-0.031}$ & 0.25$^{+0.23}_{-0.17}$ & 0.330$^{+0.192}_{-0.182}$ & 105.71$^{+11.17}_{-10.04}$ & 1.02 & 25.33 & 21.17 & 26.62 \\
    \hline
    \end{tabular}
        \footnotesize
        \begin{tablenotes}
        \footnotesize
        \item\textbf{Note.} Parameter values are marginal posterior medians, with asymmetric $1\sigma$ uncertainties from the MCMC posterior. A dash indicates that the parameter is not present in the model. The full sample has \(n_{\rm bin}=20\) histogram bins and \(E_{\rm start}=0.65\times10^{37}\)~erg, of which \(n_{\rm fit}=17\) bins enter the fits. The remaining three bins lie below \(E_{\rm start}\). For all models the free-parameter count \(k\) includes the normalization, and BIC, AIC and AICc are computed with \(N=n_{\rm fit}=17\).
        \end{tablenotes}
    \label{fit_whole}
\end{table*}

\section{Results}
\label{sec:results}

\begin{figure}[htbp!]
\centering
\includegraphics[width=\columnwidth]{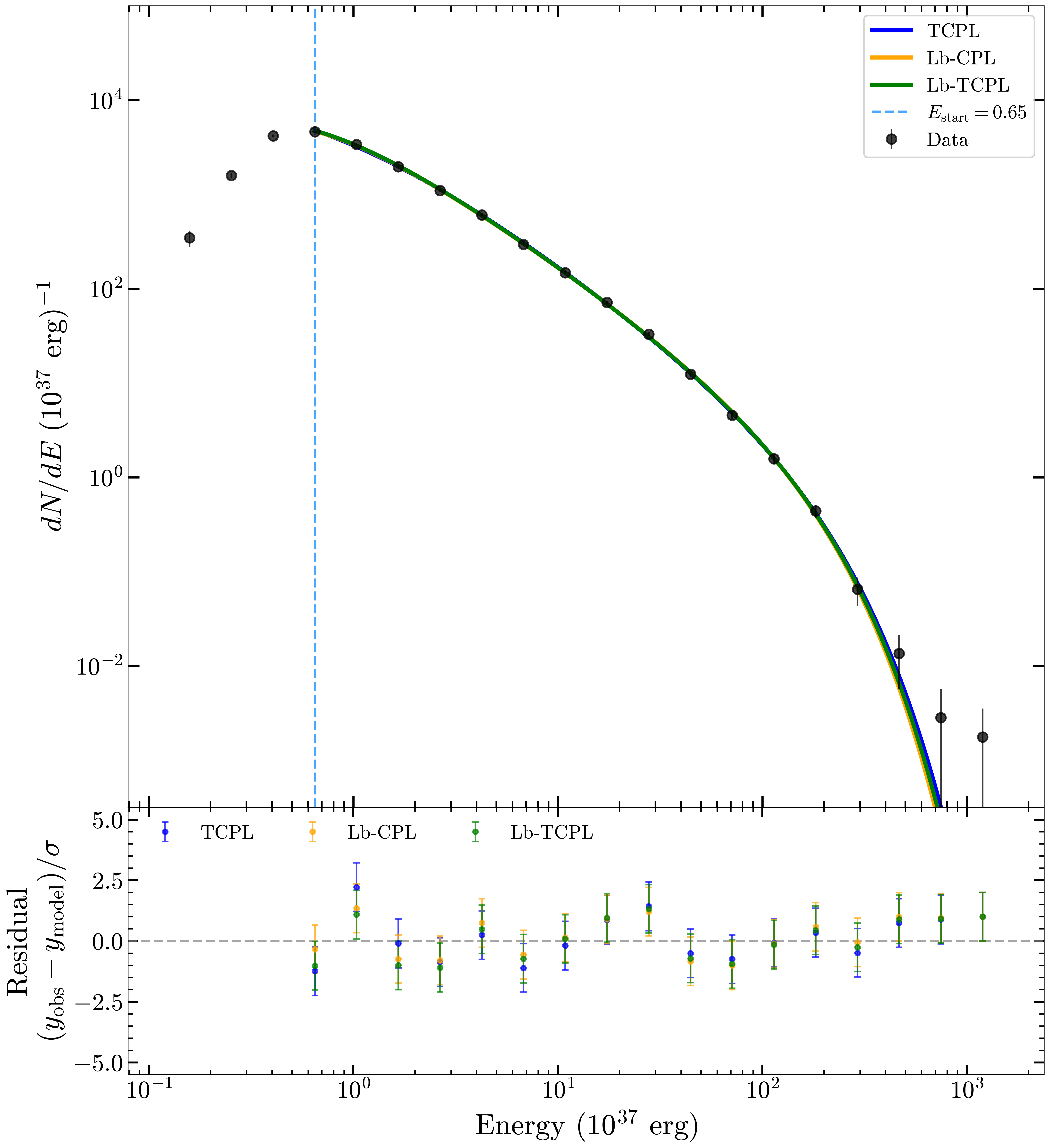}\\
\caption{Differential energy distributions of all 11,553 bursts of FRB~20240114A. \textit{Top panel:} The colored curves represent the best fits of the three competitive models: TCPL (blue), Lb-CPL (orange), and Lb-TCPL (green). The curves are drawn only for $E\ge E_{\rm start}$. The points below the vertical dashed line are shown for completeness but are not used in the fits. The vertical dashed line indicates the lower bound $E_{\rm start}$ of the fitting range. The best-fit results are given in Table~\ref{fit_whole}. Data points shown are the binned $dN/dE$ values. The error bars are the Poisson uncertainties $\sqrt{N_j}/\Delta E_j$ that are used in the fits. \textit{Bottom panel:} Normalized residuals \([y_{\rm obs} - y_{\rm model}]/\sigma\) for the three competitive models, with colors matching those in the top panel.}
\label{fig_fit_whole}
\end{figure}

We first applied the eight functional forms listed in Table~\ref{tab:pl-breakcut-types} to the binned differential energy distribution constructed from the full burst sample of FRB~20240114A (11,553 bursts, see Section~\ref{sec:methods}). The best-fit parameters and goodness-of-fit statistics are summarized in Table~\ref{fit_whole}, and the corresponding differential energy distributions with the best models are displayed in Figure~\ref{fig_fit_whole}.  

Lb-CPL minimizes all three criteria (Table~\ref{fit_whole}). Relative to Lb-CPL, Lb-TCPL has $\Delta{\rm BIC}=2.83$, $\Delta{\rm AIC}=2.00$ and $\Delta{\rm AICc}=4.12$. Its likelihood reaches the Lb-CPL value at the boundary $E_0=0$, so the BIC and AIC differences equal the extra-parameter penalties $\ln 17$ and 2. TCPL gives differences of 3.67 under each criterion. Thus all three models meet the BIC threshold, Lb-CPL and Lb-TCPL meet the AIC threshold, and only Lb-CPL lies within 2 of the minimum AICc. TPL, the best of the four forms without a cutoff, lies 264.0 BIC units above Lb-CPL. Appendix~\ref{app:null} tests four specified non-cutoff parent distributions using simulated catalogues.

The low-energy break parameter $E_b$ appearing in Lb-CPL and Lb-TCPL shows interesting behavior. In the Lb-CPL model (non-thresholded cutoff power law with a low-energy exponential suppression), the fitted $E_b$ values are generally of the same order as the low-energy fit boundary $E_{\rm start}$: for the full sample, $E_b = 0.63^{+0.05}_{-0.05}\times10^{37}$~erg, close to the full-sample fitting boundary. In the time-segmented analysis, Lb-CPL also yields $E_b$ values typically around (0.3--1.3)$\times 10^{37}\,\mathrm{erg}$. In sharp contrast, when both the threshold and the low-energy break are included simultaneously in the Lb-TCPL model, the best-fit $E_b$ becomes relatively small: for the full sample, $E_b = 0.33^{+0.19}_{-0.18}\times10^{37}$~erg, and similarly small values are found in most time segments. This suggests a degeneracy between the threshold parameter $E_0$ (via $(E+E_0)^{-\alpha}$) and the low-energy exponential break $E_b$. Both mechanisms produce a flattening at low energies, and the data cannot independently constrain them when both are present. Consequently, while Lb-CPL provides an empirically viable description of the low-energy end, Lb-TCPL appears over-parameterized for the current data quality.

The full-sample posterior medians of $\alpha$ are 1.587 (TCPL), 1.514 (Lb-CPL) and 1.535 (Lb-TCPL). Table~\ref{fit_whole} gives their credible intervals.

\begin{figure}[htbp!]
\centering
\includegraphics[width=\columnwidth]{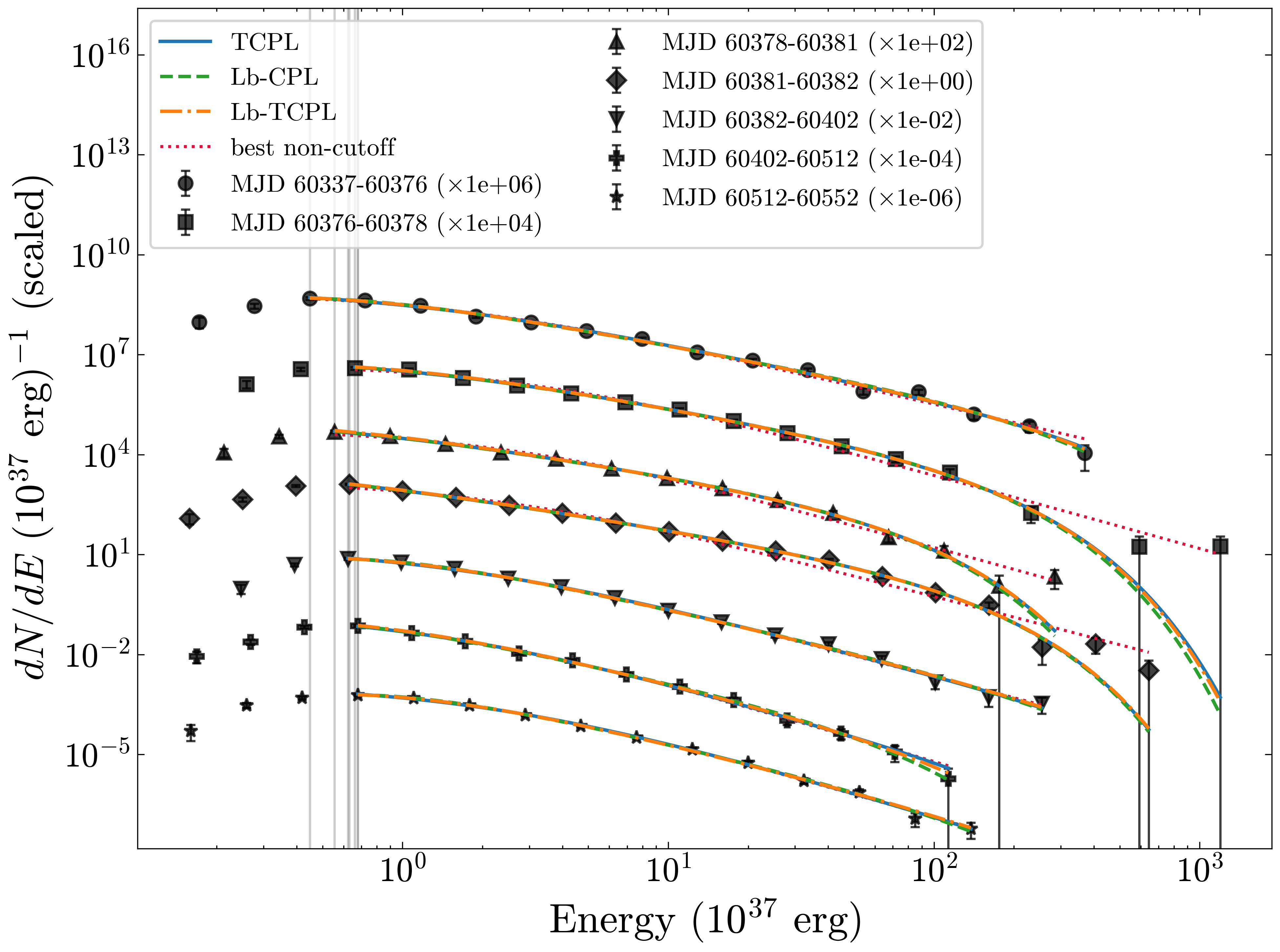}\\
\caption{Differential energy distributions for the seven temporal segments (see vertical dashed lines in Figure~\ref{fig_energy_mjd}), each rescaled by the factor given in the legend. The gray vertical lines mark the $E_{\rm start}$ of each segment. The solid, dashed and dash-dotted curves are the TCPL, Lb-CPL and Lb-TCPL fits, and the dotted red curve is the best non-cutoff model of that segment, which is TPL in all seven segments. In the four burst-rich segments the non-cutoff curve departs from the cutoff models and the cutoff description is clearly preferred ($\Delta{\rm BIC}=10.6$--$124.6$), whereas in the last three segments it nearly coincides with them and the two descriptions are not significantly distinguished ($\Delta{\rm BIC}=0.6$--$4.7$). The best-fit results are given in Table~\ref{fit_slides}.} 
\label{fig_fit_slides}
\end{figure}

\begin{figure}[htbp!]
\centering
\includegraphics[width=\columnwidth]{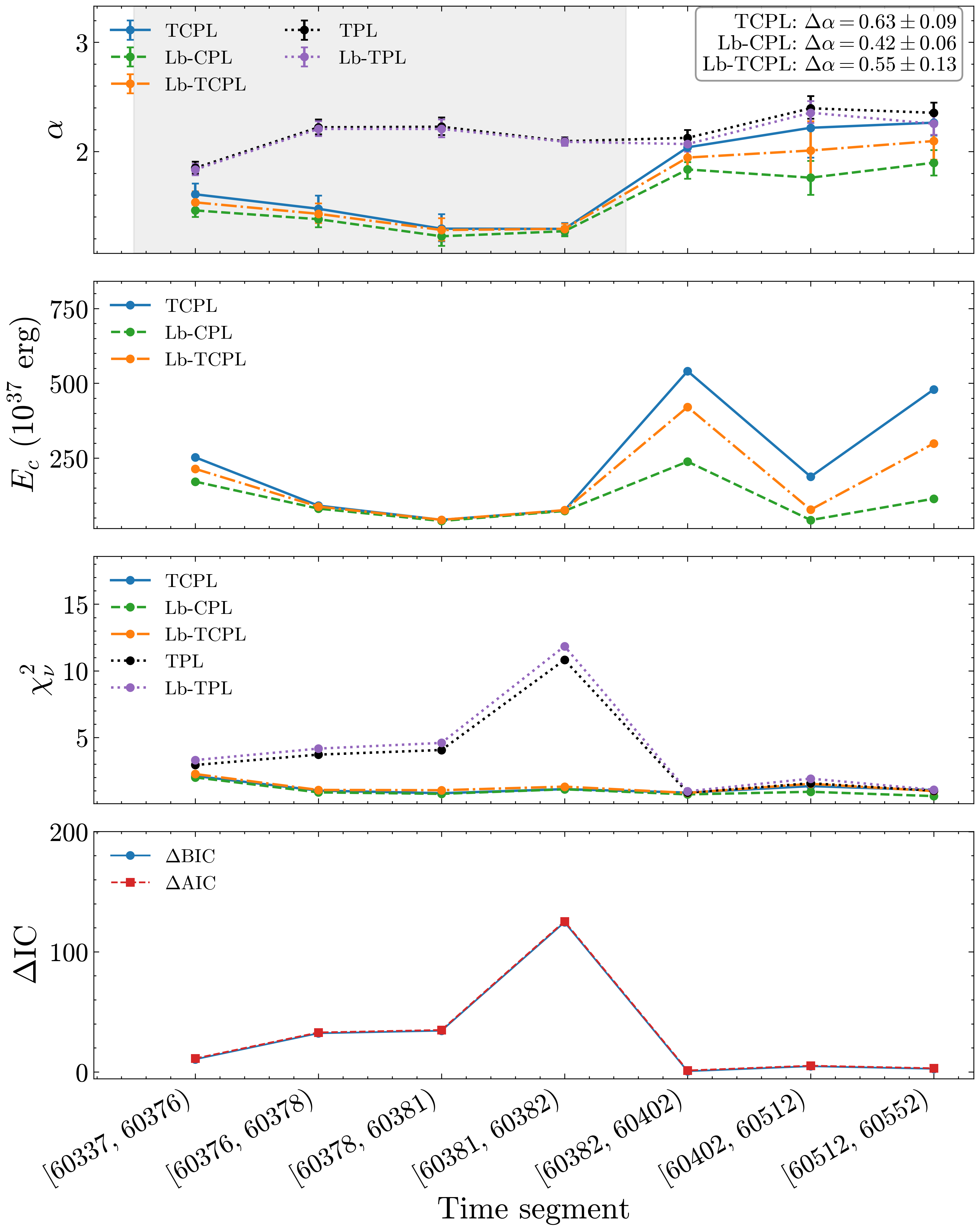}\\
\caption{Time evolution of the best-fit parameters across the seven temporal segments (see vertical dashed lines in Figure~\ref{fig_energy_mjd}). \textit{Top panel:} power-law index $\alpha$ for the three competitive cutoff models (TCPL, Lb-CPL, Lb-TCPL) and for the two non-cutoff models that are competitive in some segments (TPL, Lb-TPL), and the shaded band marks the burst-rich part of the campaign. The inset gives $\Delta\alpha$ between the merged burst-rich ([60337,60382), 6,945 bursts) and less active ([60382,60552), 4,608 bursts) samples. \textit{Middle panel:} high-energy cutoff $E_c$. \textit{Third panel:} reduced chi-square $\chi^2_\nu$. \textit{Bottom panel:} $\Delta$BIC and $\Delta$AIC in each segment, defined as the information criterion of the best non-cutoff model minus that of the best cutoff model, so that positive values indicate a preference for a cutoff. }
\label{par_evolution}
\end{figure}

To examine possible temporal evolution, we divided the entire 214-day campaign into seven contiguous time segments (see the vertical dashed lines in Figure~\ref{fig_energy_mjd}), each containing at least 1,000 bursts, with the peak segment (MJD~60381) containing 3,197 bursts. For every segment we refitted all eight models of Table~\ref{fit_whole}, regenerating the bin grid and $E_{\rm start}$ from that segment alone as described in Section~\ref{sec:methods}. The results are presented in Figure~\ref{fig_fit_slides} and Table~\ref{fit_slides}, and the parameter evolution is illustrated in Figure~\ref{par_evolution}.  

All seven segments have 12--16 fitted bins. For each segment we subtract the minimum BIC among cutoff models from the minimum among non-cutoff models. In chronological order the differences are 10.6, 32.2, 34.3 and 124.6 in the first four segments, and 0.6, 4.7 and 2.6 in the last three. Among the eight models tested, BIC therefore favors a cutoff in each of the four burst-rich segments. In each later segment, TPL lies within 5 BIC units of the best cutoff fit.

The power-law index steepens from the burst-rich to the later, less active phase. Fitting the merged early ([60337,60382), 6,945 bursts) and late ([60382,60552), 4,608 bursts) samples gives $\alpha=1.39\pm0.02\to1.82\pm0.05$ (Lb-CPL), $1.50\pm0.04\to2.13\pm0.08$ (TCPL) and $1.40\pm0.03\to1.96\pm0.12$ (Lb-TCPL). Repeating these merged fits over the usable binning range of 13--40 bins keeps $\Delta\alpha$ between $0.37$ and $0.48$ (Lb-CPL), $0.50$ and $0.80$ (TCPL) and $0.44$ and $0.58$ (Lb-TCPL). The corresponding ranges of $\Delta\alpha/\sigma_{\Delta\alpha}$ are 6.1--8.6, 4.2--9.7 and 3.9--6.3. Here $\Delta\alpha=\alpha_{\rm late}-\alpha_{\rm early}$ and $\sigma_{\Delta\alpha}$ combines the errors of the two disjoint samples in quadrature, using the mean of the upper and lower $1\sigma$ uncertainties for each. The fiducial fits use the bin count selected separately for each sample, while the scan imposes the same initial bin count on both.

The cutoff energy $E_c$ shows no monotonic trend, but its segment-to-segment scatter is not small: for Lb-CPL, the best-supported model, $E_c$ ranges from $40$ to $238\times10^{37}$~erg over the seven segments, and for TCPL from $44$ to $541\times10^{37}$~erg. The merged burst-rich and less active samples give $96.5^{+9.1}_{-8.2}$ and $103.3^{+32.3}_{-22.5}\times10^{37}$~erg for Lb-CPL, and $112.9^{+13.5}_{-12.0}$ and $318.6^{+359.4}_{-146.8}\times10^{37}$~erg for TCPL. The late TCPL interval is particularly broad, limiting inferences about evolution of the cutoff scale. The low-energy fitting boundary $E_{\rm start}$ also shows no systematic evolution, remaining in the range $(0.45$--$0.68)\times10^{37}$~erg.

We have repeated the whole analysis for bin numbers from 10 to 40, and we describe the result in Appendix~\ref{app:robustness}: the preference for a cutoff persists over these full-sample grids.

\begin{table*}[htbp]
\centering
\renewcommand{\arraystretch}{1.14}
\tabcolsep=0.22cm
\caption{Fitting Results for All Time Segments of FRB 20240114A.}
\begin{tabular}{cccccccccc}
\hline
Time segment & $E_{\rm start}$ & Model & $\alpha$ & $E_0$ & $E_b$ & $E_c$ & $\chi^2_\nu$ & BIC & $\Delta$BIC \\
(MJD) & ($10^{37}\,\mathrm{erg}$) & & & ($10^{37}\,\mathrm{erg}$) & ($10^{37}\,\mathrm{erg}$) & ($10^{37}\,\mathrm{erg}$) & & & \\
\hline
\hline
\multirow{4}{*}{\shortstack{[60337,\\ 60376)\\ ($N=1249$)}} & \multirow{4}{*}{0.45} & TCPL & 1.61$^{+0.10}_{-0.09}$ & 0.98$^{+0.25}_{-0.21}$ & -- & 252.61$^{+177.46}_{-83.18}$ & 2.11 & 33.48 & 0.7 \\
 &  & Lb-CPL & 1.46$^{+0.06}_{-0.06}$ & -- & 0.60$^{+0.09}_{-0.09}$ & 171.48$^{+61.31}_{-43.67}$ & 2.00 & 32.74 & 0.0 \\
 &  & Lb-TCPL & 1.53$^{+0.10}_{-0.08}$ & 0.52$^{+0.36}_{-0.35}$ & 0.18$^{+0.25}_{-0.13}$ & 214.08$^{+123.95}_{-61.32}$ & 2.26 & 35.45 & 2.7 \\
 &  & TPL & 1.85$^{+0.06}_{-0.05}$ & 1.52$^{+0.23}_{-0.20}$ & -- & -- & 2.94 & 43.31 & 10.6 \\
\hline
\multirow{4}{*}{\shortstack{[60376,\\ 60378)\\ ($N=1316$)}} & \multirow{4}{*}{0.66} & TCPL & 1.47$^{+0.12}_{-0.11}$ & 0.98$^{+0.33}_{-0.28}$ & -- & 91.25$^{+27.36}_{-19.21}$ & 1.01 & 21.74 & 1.3 \\
 &  & Lb-CPL & 1.38$^{+0.07}_{-0.07}$ & -- & 0.68$^{+0.15}_{-0.15}$ & 81.34$^{+17.31}_{-14.29}$ & 0.88 & 20.44 & 0.0 \\
 &  & Lb-TCPL & 1.43$^{+0.10}_{-0.08}$ & 0.45$^{+0.40}_{-0.31}$ & 0.27$^{+0.25}_{-0.19}$ & 87.93$^{+21.78}_{-16.24}$ & 1.06 & 23.15 & 2.7 \\
 &  & TPL & 2.22$^{+0.07}_{-0.06}$ & 3.17$^{+0.44}_{-0.37}$ & -- & -- & 3.71 & 52.64 & 32.2 \\
\hline
\multirow{4}{*}{\shortstack{[60378,\\ 60381)\\ ($N=1183$)}} & \multirow{4}{*}{0.55} & TCPL & 1.29$^{+0.13}_{-0.12}$ & 0.46$^{+0.27}_{-0.21}$ & -- & 43.81$^{+11.89}_{-8.43}$ & 0.82 & 18.40 & 0.2 \\
 &  & Lb-CPL & 1.22$^{+0.09}_{-0.09}$ & -- & 0.32$^{+0.15}_{-0.14}$ & 40.04$^{+8.95}_{-6.83}$ & 0.77 & 18.22 & 0.0 \\
 &  & Lb-TCPL & 1.28$^{+0.11}_{-0.10}$ & 0.22$^{+0.25}_{-0.15}$ & 0.13$^{+0.16}_{-0.09}$ & 43.89$^{+10.94}_{-8.09}$ & 1.04 & 20.86 & 2.6 \\
 &  & TPL & 2.23$^{+0.09}_{-0.08}$ & 2.52$^{+0.40}_{-0.35}$ & -- & -- & 4.06 & 52.52 & 34.3 \\
\hline
\multirow{4}{*}{\shortstack{[60381,\\ 60382)\\ ($N=3197$)}} & \multirow{4}{*}{0.63} & TCPL & 1.29$^{+0.06}_{-0.05}$ & 0.30$^{+0.12}_{-0.11}$ & -- & 75.44$^{+9.74}_{-8.20}$ & 1.12 & 24.49 & 0.1 \\
 &  & Lb-CPL & 1.27$^{+0.04}_{-0.05}$ & -- & 0.28$^{+0.09}_{-0.09}$ & 73.44$^{+8.50}_{-7.98}$ & 1.11 & 24.41 & 0.0 \\
 &  & Lb-TCPL & 1.29$^{+0.05}_{-0.05}$ & 0.15$^{+0.14}_{-0.10}$ & 0.13$^{+0.13}_{-0.09}$ & 76.22$^{+8.95}_{-8.16}$ & 1.31 & 27.18 & 2.8 \\
 &  & TPL & 2.09$^{+0.04}_{-0.04}$ & 2.19$^{+0.19}_{-0.19}$ & -- & -- & 10.82 & 148.97 & 124.6 \\
\hline
\multirow{4}{*}{\shortstack{[60382,\\ 60402)\\ ($N=1716$)}} & \multirow{4}{*}{0.62} & TCPL & 2.04$^{+0.08}_{-0.08}$ & 1.38$^{+0.22}_{-0.20}$ & -- & 540.85$^{+304.74}_{-274.34}$ & 0.86 & 18.92 & 2.1 \\
 &  & Lb-CPL & 1.83$^{+0.07}_{-0.08}$ & -- & 1.05$^{+0.13}_{-0.14}$ & 238.43$^{+296.22}_{-107.37}$ & 0.73 & 16.81 & 0.0 \\
 &  & Lb-TCPL & 1.94$^{+0.10}_{-0.11}$ & 0.76$^{+0.43}_{-0.48}$ & 0.30$^{+0.36}_{-0.21}$ & 420.85$^{+372.54}_{-231.73}$ & 0.84 & 19.45 & 2.6 \\
 &  & TPL & 2.12$^{+0.07}_{-0.06}$ & 1.54$^{+0.20}_{-0.18}$ & -- & -- & 0.87 & 17.45 & 0.6 \\
\hline
\multirow{4}{*}{\shortstack{[60402,\\ 60512)\\ ($N=1315$)}} & \multirow{4}{*}{0.68} & TCPL & 2.22$^{+0.17}_{-0.27}$ & 1.13$^{+0.31}_{-0.35}$ & -- & 188.07$^{+482.94}_{-131.32}$ & 1.35 & 16.74 & 0.0 \\
 &  & Lb-CPL & 1.76$^{+0.16}_{-0.16}$ & -- & 0.67$^{+0.23}_{-0.23}$ & 43.00$^{+30.86}_{-15.00}$ & 0.92 & 17.02 & 0.3 \\
 &  & Lb-TCPL & 2.01$^{+0.27}_{-0.24}$ & 0.62$^{+0.50}_{-0.41}$ & 0.16$^{+0.28}_{-0.12}$ & 77.65$^{+360.17}_{-38.49}$ & 1.52 & 19.22 & 2.5 \\
 &  & TPL & 2.40$^{+0.11}_{-0.09}$ & 1.40$^{+0.26}_{-0.22}$ & -- & -- & 1.56 & 21.48 & 4.7 \\
\hline
\multirow{4}{*}{\shortstack{[60512,\\ 60552)\\ ($N=1577$)}} & \multirow{4}{*}{0.68} & TCPL & 2.26$^{+0.11}_{-0.12}$ & 1.91$^{+0.29}_{-0.29}$ & -- & 479.42$^{+355.41}_{-287.63}$ & 1.05 & 17.61 & 3.8 \\
 &  & Lb-CPL & 1.90$^{+0.12}_{-0.12}$ & -- & 1.25$^{+0.19}_{-0.18}$ & 114.41$^{+241.14}_{-48.49}$ & 0.60 & 13.82 & 0.0 \\
 &  & Lb-TCPL & 2.10$^{+0.15}_{-0.17}$ & 0.95$^{+0.61}_{-0.63}$ & 0.39$^{+0.45}_{-0.26}$ & 299.12$^{+443.82}_{-193.78}$ & 0.98 & 16.30 & 2.5 \\
 &  & TPL & 2.35$^{+0.10}_{-0.09}$ & 2.07$^{+0.29}_{-0.26}$ & -- & -- & 1.01 & 16.45 & 2.6 \\
\hline
\end{tabular}
\begin{tablenotes}
\footnotesize
\item \textbf{Note.} All eight models of Table~\ref{fit_whole} were fitted in every segment. Only the three competitive cutoff models (TCPL, Lb-CPL, Lb-TCPL) and the best non-cutoff model of that segment are listed. The best non-cutoff model is TPL in all seven segments, and in [60382,60402) it is statistically indistinguishable from the best cutoff model. The number of fitted bins is $n_{\rm fit}=15$, 15, 14, 16, 14, 12 and 12 for the seven segments, in the order listed. $E_{\rm start}$ is the data-derived lower bound of the fitting range, fixed during fitting. $E_0$ is a free parameter for thresholded models (TPL, TCPL, Lb-TCPL) and $E_b$ for the low-break models. For all models, the free-parameter count \(k\) includes the normalization ($k=3$ for TPL, $k=4$ for TCPL and Lb-CPL, and $k=5$ for Lb-TCPL), and BIC is computed with \(N = n_{\rm fit}\). $\Delta{\rm BIC}$ is measured from the best model of the same segment, so it is zero for the preferred model. Positive values mean that the model is disfavoured. Parameters and $\chi^2_\nu$ refer to the posterior medians. The BIC uses the maximized likelihood for each model.
\end{tablenotes}
\label{fit_slides}
\end{table*}

\section{Discussion}
\label{sec:discussion}

The full-sample comparison favors the models that contain a high-energy cutoff: the best cutoff model (Lb-CPL) is preferred over the best non-cutoff form of our framework (TPL) by $\Delta{\rm BIC}=264$. The preference is strongest in the segment that contains the largest number of bursts: for the segment covering MJD 60381 ($N=3{,}197$) the best non-cutoff model is disfavoured by $\Delta{\rm BIC}=124.6$, the largest value among the seven segments, whereas the four burst-rich segments as a group give $\Delta{\rm BIC}=10.6$--$124.6$. This preference applies to the functions tested here and to the FAST sample.

Observing band, sensitivity and the identification of multi-peaked events can affect the measured energy distribution. Campaigns at other frequencies have detected energetic bursts from this source \citep{2026arXiv260518513O,2025RAA....25h5009H,2025ApJ...992..185W}. Band-limited emission can further affect which bursts enter each sample \citep{2025arXiv250318084H}.

For each of the three competitive cutoff models in Table~\ref{fit_whole}, we integrate $dN/dE$ above $10^{40}$ erg using the unrounded posterior medians of the shape parameters and the fitted normalization $10^B$. The expectations are $8.2\times10^{-4}$ (Lb-CPL), $1.2\times10^{-3}$ (Lb-TCPL) and $2.1\times10^{-3}$ (TCPL). FAST recorded one burst above this threshold, at $1.51\times10^{40}$ erg, in 33.86 h ($0.030$ h$^{-1}$). All three models thus underpredict the number of bursts above this threshold. The fitted slopes differ between activity phases, so combining the phases may affect the shape of the tail. An additional high-energy component is another possibility. The single detection cannot distinguish between these possibilities. Although the binned data favor models with a cutoff, the discrepancy at the highest energies limits the physical interpretation of $E_c$. The present data do not establish a source-intrinsic cutoff. HyperFlash detected 178 unique high-fluence bursts, with characteristic energies of $10^{40}$--$10^{42}$ erg under a fixed 1 GHz bandwidth convention, whereas we use the bandwidth estimated for each FAST burst. The combined HyperFlash and \'{E}CLAT campaigns accumulated 4,234 telescope-hours, including overlapping observations, corresponding to 2,862 non-overlapping hours on source \citep{2026arXiv260518513O}. KM40M detected eight S-band bursts in 318 h across its energy range \citep{2025RAA....25h5009H}. These detections motivate further tests of the high-energy tail, but differences in band, energy convention, sensitivity and exposure preclude a threshold-matched comparison with FAST.

If the characteristic scale has an intrinsic component, a finite magnetic-energy reservoir could suppress the largest avalanches \citep{2021ApJ...909...69A}. An exponential tail assigns a small but finite probability to higher energies. In a separate interpretation, \citet{2025ApJ...979L..42W} related breaks in the cumulative distributions of three other repeaters to the point at which starquake fractures reach the base of the crust.

The three competitive cutoff models give larger $\alpha$ in the later FAST sample, with $\Delta\alpha=0.42$--$0.63$. \citet{2026MNRAS.549.1056L} also reported a change in the energy distribution using the same FAST catalogue. Their $\beta$ parametrizes a fit to the cumulative distribution, whereas our $\alpha$ is the exponent of the power-law factor in $dN/dE$. The comparison is qualitative and shares the selection effects of the FAST data. The smaller BIC differences in the later segments leave both cutoff and non-cutoff descriptions viable.

\section{Conclusions}
\label{sec:conclusions}
In this work, we have performed a comprehensive statistical analysis of the differential energy distribution of the hyperactive repeating FRB~20240114A, based on 11,553 bursts detected by FAST. We systematically compared eight variants of power-law models, all derived from the generic form \(p(E)\propto f_{\mathrm{low}}(E)\,E^{-\alpha}\,g_{\mathrm{high}}(E)\), where \(f_{\mathrm{low}}\) accounts for low-energy suppression (a threshold shift, an exponential suppression, or both) and \(g_{\mathrm{high}}\) accounts for a high-energy exponential cutoff \(\exp(-E/E_c)\). The main findings of our analysis are as follows.

\begin{enumerate}
    \item \textbf{A simple functional framework for the energy distribution of repeating FRBs.} We propose a set of power-law-based functions that describes the differential energy distribution of repeating FRBs more completely than a single power law. The framework contains eight forms built from the same three ingredients: an underlying power law with three optional modifications ($E_0$, $E_b$ and $E_c$), used singly or in combination (Table~\ref{tab:pl-breakcut-types}).

    \item \textbf{Application to the FAST sample of FRB 20240114A.} Among the eight models tested on the full FAST sample, those with a high-energy cutoff are preferred by BIC. The best cutoff model (Lb-CPL) is preferred over the best non-cutoff form of the framework (TPL) by $\Delta{\rm BIC}=264$, and the three competitive cutoff models give $\chi^2_\nu=0.86$--$1.14$, whereas the non-cutoff forms give $\chi^2_\nu\ge19.85$. At the low-energy end the two suppression mechanisms are degenerate: when both are included in the same model, the fitted $E_b$ becomes $0.33^{+0.19}_{-0.18}\times10^{37}$~erg, so the current data cannot constrain them independently. Within the same model family, BIC favors a cutoff in each of the four burst-rich segments ($\Delta{\rm BIC}=10.6$--$124.6$), while in the last three segments the cutoff and non-cutoff descriptions are not strongly distinguished ($\Delta{\rm BIC}=0.6$--$4.7$).

    \item \textbf{Temporal evolution of the fitted parameters.} Dividing the campaign into seven segments, the power-law index differs clearly between the first four and the last three. It increases between the merged early and late samples from $1.39\pm0.02$ to $1.82\pm0.05$ (Lb-CPL), from $1.50\pm0.04$ to $2.13\pm0.08$ (TCPL), and from $1.40\pm0.03$ to $1.96\pm0.12$ (Lb-TCPL), corresponding to $\Delta\alpha=0.42\pm0.06$, $0.63\pm0.09$ and $0.55\pm0.13$, and the change is significant for each of these three models; the per-segment values are given in Table~\ref{fit_slides}. The cutoff energy $E_c$, in contrast, shows no monotonic trend across the seven segments.
\end{enumerate}

In summary, our results provide a detailed differential-distribution model comparison for FRB~20240114A within the simple framework of Equation~(\ref{eq:generic}). The main purpose of this paper is to propose that framework: eight power-law-based functions, all built from the same three ingredients, which together describe the energy distribution of the FAST repeater sample more completely than a single power law. For the full sample, BIC favors models in this framework with both an effective low-energy correction and a high-energy cutoff, while the two low-energy suppression mechanisms remain degenerate with the current data. For this source the observed time-dependent power-law index offers an empirical constraint for theoretical models.

\begin{acknowledgments}
We are grateful to the anonymous referee for valuable comments and suggestions.
This work is supported by the National Natural Science Foundation of China (grant Nos. 12422307, 12373053, 12373052, 12321003, and 12393813)
and the CAS Project for Young Scientists in Basic Research (grant No. YSBR-063).
AI-assisted tools were used for language polishing and for checking the manuscript and the reference list. All content has been verified by the authors, who take full responsibility for it.
\end{acknowledgments}

\appendix
\section{Robustness to binning choices}
\label{app:robustness}
\begin{figure}[htbp!]
\centering
\includegraphics[width=0.92\columnwidth]{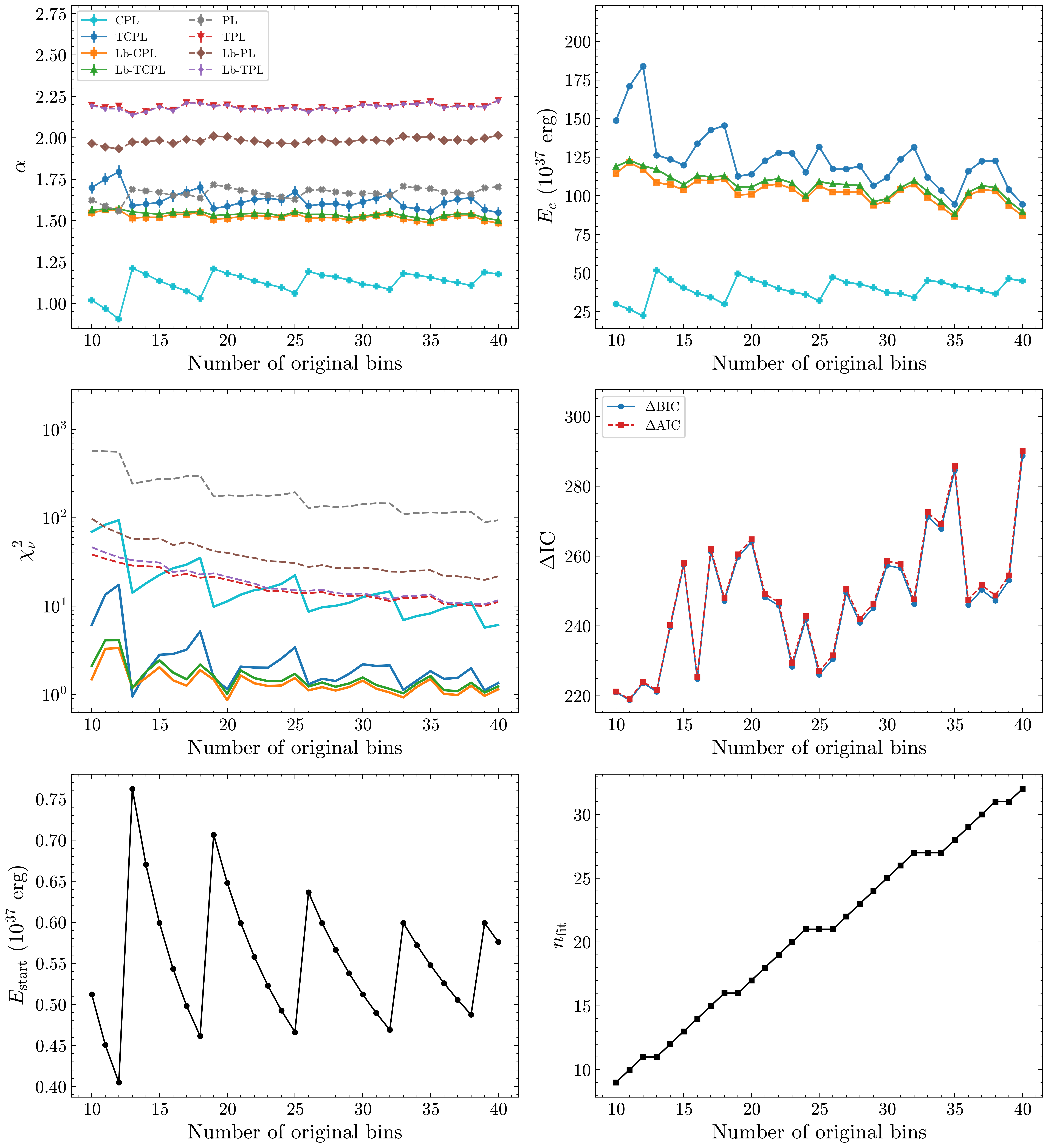}\\
\caption{Binning robustness test for all eight models. The number of bins is varied from 10 to 40, and the whole analysis is repeated for each choice. \textit{Top-left:} power-law index $\alpha$, where solid curves are the cutoff models and dashed curves the non-cutoff models. \textit{Top-right:} high-energy cutoff $E_c$, shown for the four models that contain a cutoff term (CPL, TCPL, Lb-CPL and Lb-TCPL). \textit{Middle-left:} reduced chi-square, on a logarithmic scale. \textit{Middle-right:} $\Delta$BIC and $\Delta$AIC between the best non-cutoff and the best cutoff model, with positive values meaning that the cutoff model is preferred. \textit{Bottom-left:} the lower bound of the fitting range, $E_{\rm start}$, derived from the peak of the binned $dN/dE$ for each bin number, and \textit{bottom-right:} the corresponding number of fitted bins, $n_{\rm fit}$. The steps in these two lower panels are the origin of the sawtooth pattern seen in $\alpha$ and $E_c$: when the grid shifts with respect to the peak of the distribution, $E_{\rm start}$ moves to a neighbouring bin and the fitted range changes by one bin. Apart from these steps, the best non-cutoff model is disfavoured by $\Delta{\rm BIC}\gtrsim 200$ at every bin number.}
\label{fig:binning_robustness}
\end{figure}

The binning scheme adopted in our fiducial analysis follows the empirical prescription of \citet{2015ApJ...814...19A} ($n_{\rm bin} = \log_{10}(x_2/x_1)\times 5$, rounded down). To test how much our conclusions depend on this choice, we varied the number of bins from 10 to 40 and repeated the whole analysis, starting again from the bin grid and $E_{\rm start}$, for all eight models. Figure~\ref{fig:binning_robustness} shows the resulting best-fit values of $\alpha$, $E_c$ and $\chi^2_\nu$, together with the information-criterion differences between the best non-cutoff and the best cutoff model.

The behaviour of the models is not uniform at the coarse-binning end. At 10--12 bins the bin occupancy is large and the cutoff models, TCPL in particular, swing in $\alpha$ and $E_c$, with $\chi^2_\nu$ reaching 17.5. The non-cutoff models degrade as well. For 13 or more bins the Lb-CPL and Lb-TCPL posterior medians span a narrower range ($\alpha=1.49$--$1.55$ and $E_c=87$--$111\times10^{37}$ erg for Lb-CPL, and $\alpha=1.50$--$1.56$ and $E_c=88$--$117\times10^{37}$ erg for Lb-TCPL), while TCPL scatters more ($\alpha=1.55$--$1.70$, $E_c=95$--$145\times10^{37}$~erg). We therefore take 13 bins as the lower limit of the usable range. The fiducial value, $n_{\rm bin}=20$, lies well inside it.

Irrespective of the bin number, the best non-cutoff model is always TPL and the best cutoff model is Lb-CPL (TCPL at 13 bins), and the preference for a high-energy cutoff does not depend on the binning: between the best non-cutoff and the best cutoff model $\Delta{\rm BIC}$ varies between 219 and 289, and $\Delta{\rm AIC}$ between 219 and 290, over the whole range of 10--40 bins (middle-right panel of Figure~\ref{fig:binning_robustness}). What does depend on the binning is how well the data can be described at all: the best non-cutoff model has $\chi^2_\nu$ between 38 at 10 bins and 11 at 40 bins.

The sawtooth pattern of the curves is a discrete effect of the bin grid rather than a change in the fitted distribution. As the number of bins changes, the logarithmic grid shifts with respect to the peak of the binned $dN/dE$, so the bin that defines $E_{\rm start}$ jumps between two neighbouring bins and the fitted range changes by one bin. The resulting steps in $\alpha$ and $E_c$ are visible in the top-left and top-right panels of Figure~\ref{fig:binning_robustness}, and the two lower panels of that figure show $E_{\rm start}$ and the number of fitted bins directly. Because every grid is built from the same observed minimum and maximum energies, all binning choices are conditioned on the same two extreme order statistics; the highest fitted bin is anchored on the largest observed energy and contains only a few events. These panels are therefore a descriptive summary of correlated choices, not an uncertainty distribution.

In summary, the energy distribution of the hyperactive repeating FRB~20240114A is well described by the models that include a high-energy exponential cutoff (TCPL, Lb-CPL, Lb-TCPL). For the full sample, these three models give $\alpha=1.587$ (TCPL), $1.514$ (Lb-CPL) and $1.535$ (Lb-TCPL). In the time-resolved analysis the index steepens from the burst-rich to the less active part of the campaign by $\Delta\alpha=0.42$--$0.63$ depending on the model, and the change is significant in every case. The evidence for a high-energy cutoff is concentrated in the burst-rich phase and is weak in the later segments, where a non-cutoff description remains competitive, and the precision of the cutoff energy varies across segments and models. The low-energy break parameter $E_b$ is well-constrained in the Lb-CPL model but becomes degenerate with the threshold effect in Lb-TCPL, indicating that an additional low-energy exponential suppression is not independently required by the current data. A more detailed treatment of the low-energy regime, including completeness corrections, is left to future work.

\section{Injection-recovery test of the high-energy cutoff}
\label{app:null}

We ask how often finite samples drawn from four parent distributions without an exponential cutoff yield a cutoff preference as large as that in the FAST data. The parents are TPL, Lb-PL, Lb-TPL and a continuous broken power law,
\begin{equation}
\frac{dN}{dE}\propto
\begin{cases}
(E/E_b)^{-\alpha_1}, & E\le E_b,\\[2pt]
(E/E_b)^{-\alpha_2}, & E>E_b,
\end{cases}
\label{eq:bpl}
\end{equation}
with differential slopes $\alpha_1$ and $\alpha_2$ below and above $E_b$. The cumulative breaks reported by \citet{2025ApJ...979L..42W} motivate this additional parent. We fit its differential slopes and break energy to the FAST data, obtaining $\alpha_1=1.26$, $\alpha_2=2.49$ and $E_b=21.7\times10^{37}$ erg. For each parent we draw 1,000 catalogues of 11,553 bursts with fixed parent parameters by inverse-transform sampling on a numerical grid from the observed minimum to $10^6$ times that energy. This finite grid approximates the parent tail. We rebuild the bins and fitting boundary for every catalogue and fit the eight models of Table~\ref{fit_whole} plus the broken power law. The latter has uniform priors on $\alpha_1\in[0,4]$, $\alpha_2\in[0,6]$ and $E_b/(10^{37}\,{\rm erg})\in[0.05,500]$. For this simulation test we retain the same statistic for the real and simulated samples: $S=-2\ln L(\tilde{\theta})+k\ln n_{\rm fit}$, evaluated at the vector of marginal posterior medians $\tilde{\theta}$. We define $\Delta S$ as the minimum non-cutoff score minus the minimum cutoff score. The BIC in the main analysis uses the maximized likelihood.

\begin{figure}[htbp!]
\centering
\includegraphics[width=\columnwidth]{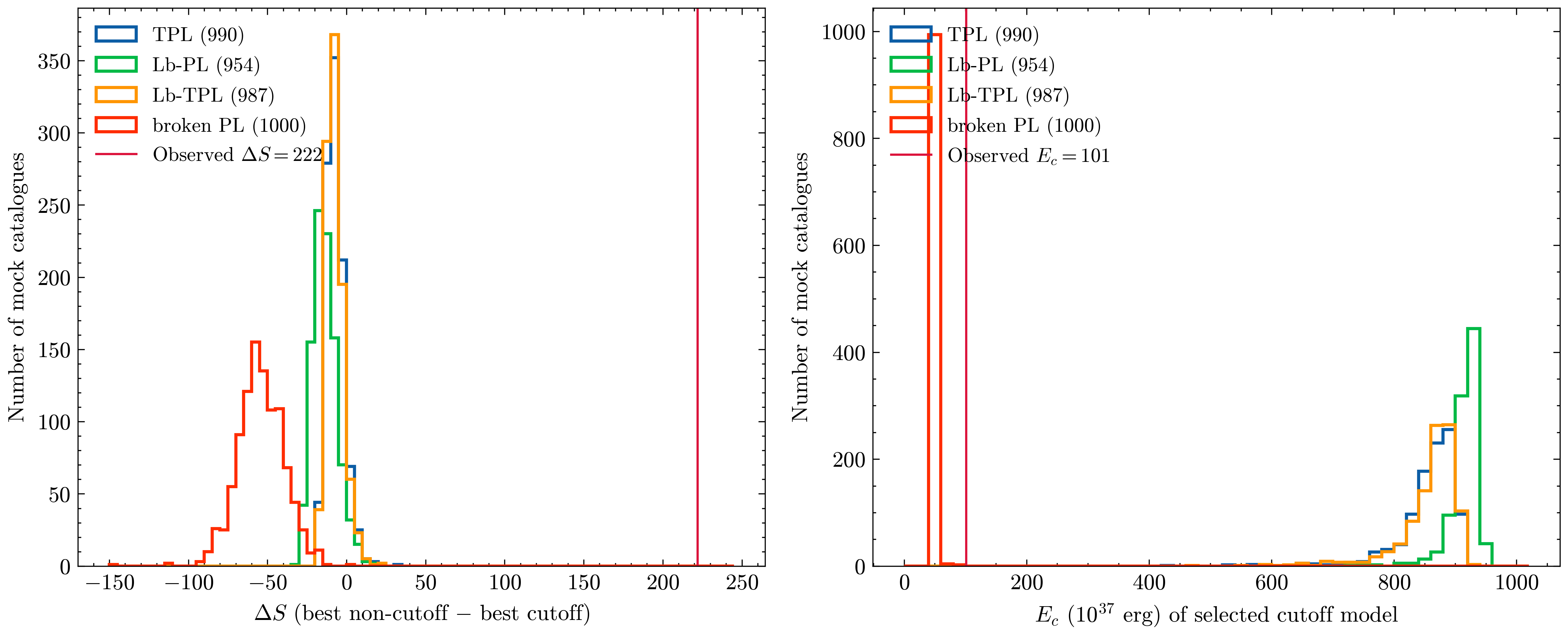}\\
\caption{Injection-recovery test of the high-energy cutoff. \textit{Left:} distribution of $\Delta S$ (best non-cutoff minus best cutoff model) for the 3,931 catalogues with finite scores for all nine fits (990 TPL, 954 Lb-PL, 987 Lb-TPL and 1,000 broken-power-law catalogues). The red line marks the value measured in the real data, $\Delta S=222.0$. \textit{Right:} distribution of the fitted cutoff energy $E_c$ of the best cutoff model in the same mock samples. The red line marks the observed $E_c=101\times10^{37}$~erg.}
\label{fig:null}
\end{figure}

For the observed data the broken power law gives the lowest non-cutoff score ($S=244.5$) and Lb-CPL gives the lowest cutoff score ($S=22.5$), yielding $\Delta S=222.0$. Of the 4,000 draws, 69 returned non-finite likelihoods for all four cutoff models (the implementation rejects a predicted bin density that underflows to zero). These comprise 10 TPL, 46 Lb-PL and 13 Lb-TPL draws. We exclude them from both panels of Figure~\ref{fig:null} and from all summaries. Across the remaining catalogues the four parent-specific median values of $\Delta S$ range from $-54.7$ to $-7.8$. The largest value among the 3,931 evaluable mocks is 32.5. For the TPL, Lb-PL and Lb-TPL parents the median recovered $E_c$ of the selected cutoff model lies between 868 and 920 in units of $10^{37}$ erg, near its prior upper bound of 1,000. For the broken-power-law parent the median $E_c$ is 49 in the same units. In this group 999 of 1,000 mocks favor a non-cutoff model and one favors a cutoff ($\Delta S=4.13$). In a sensitivity check with 20 TPL mocks and an upper prior bound on $E_c$ of $10^{42}$ erg, the median $\Delta S$ was $-3.1$ and the maximum was 1.8.

None of the 3,931 evaluable catalogues reproduced the observed score difference. The 69 failed comparisons provide no score and do not contribute to this statement. This result is conditional on the fitted parent shapes, numerical sampling range and binning procedure. It leaves open the effects of observational selection and of other possible parent shapes.

\section{Poisson-likelihood cross-check}
\label{app:poisson}
The Gaussian approximation used in the main analysis is least reliable in the bins holding one or two events, and our Gaussian fit cannot treat empty bins. We therefore repeat the full-sample comparison with a Poisson likelihood acting on the raw counts,
\begin{equation}
\ln\mathcal{L} = \sum_j \left[N_j\ln\mu_j-\mu_j\right], \qquad \mu_j = N_{\rm diff}^{\rm theo}(E_j)\,\Delta E_j,
\end{equation}
where $E_j$ is the geometric bin centre and $\Delta E_j$ is the linear bin width. The Gaussian and Poisson fits use the same centre-times-width approximation for expected counts. The Poisson fit retains all original bins from the peak bin through the bin containing the largest energy, including any with $N_j=0$. For this catalogue all 17 fitted bins are populated. The first fitted bin has a lower edge $0.512\times10^{37}$ erg and has centre $E_{\rm start}=0.648\times10^{37}$ erg. Table~\ref{tab:poisson} reports the marginal posterior medians and the BIC differences relative to Lb-CPL within each likelihood.

\begin{table*}[htbp]
\centering
\renewcommand{\arraystretch}{1.5}
\caption{Gaussian and Poisson full-sample fits for the competitive cutoff models and the best non-cutoff model.}
\label{tab:poisson}
\begin{tabular}{lcccccc}
\hline
Model & $\alpha_{\rm G}$ & $\alpha_{\rm P}$ & $E_{c,\rm G}$ & $E_{c,\rm P}$ & $\Delta{\rm BIC}_{\rm G}$ & $\Delta{\rm BIC}_{\rm P}$ \\
      & & & ($10^{37}$ erg) & ($10^{37}$ erg) & & \\
\hline
\hline
TPL & 2.199 & 2.006 & -- & -- & 264.0 & 155.4 \\
TCPL & 1.587 & 1.625 & 114.1 & 134.1 & 3.7 & 1.0 \\
Lb-CPL & 1.514 & 1.540 & 101.1 & 116.0 & 0.0 & 0.0 \\
Lb-TCPL & 1.535 & 1.573 & 105.7 & 123.1 & 2.8 & 2.5 \\
\hline
\end{tabular}
\end{table*}

Both likelihoods favor Lb-CPL over TPL, with $\Delta{\rm BIC}=264.0$ (Gaussian) and 155.4 (Poisson) and $\Delta{\rm AIC}=264.8$ and 156.3, respectively. For Lb-CPL the posterior median of $\alpha$ moves from 1.514 to 1.540 and that of $E_c$ from 101.1 to $116.0\times10^{37}$ erg. The full-sample preference for a cutoff within this model family persists, although its numerical strength depends on the likelihood.

\bibliography{sample701}{}
\bibliographystyle{aasjournalv7}


\end{CJK*}
\end{document}